\documentclass{article}
\usepackage{amsmath,amsfonts,graphicx}
\usepackage[square,numbers,sort&compress]{natbib}
\usepackage{fullpage}
\usepackage{xcolor}
\usepackage{pdflscape}
\usepackage{hyperref}
\usepackage{multicol,multirow}
\usepackage{authblk}

\title{Structuring contact matrices only by age biases epidemic model outcomes}
\author[1,*]{Tom Britton}
\author[2,3,*,$\dagger$]{Leon Danon}
\author[4,5,*]{Nick Golding}
\author[6,7,*]{Michael J. Plank}

\affil[1]{Department of Mathematics, Stockholm University, Sweden}
\affil[2]{School of Engineering Mathematics and Technology, University of Bristol, UK}
\affil[3]{Jean Golding Institute, University of Bristol, UK}
\affil[4]{Infectious Disease Ecology and Modelling, The Kids Research Institute Australia, Australia}
\affil[5]{School of Physics, Mathematics and Computing, The University of Western Australia, Australia}
\affil[6]{School of Mathematics and Statistics, University of Canterbury, Christchurch, New Zealand}
\affil[7]{Te P\=unaha Matatini, University of Auckland, Auckland, New Zealand}
\affil[*]{All authors contributed equally and are listed in alphabetical order}
\affil[$\dagger$]{Email for correspondence: l.danon@bristol.ac.uk}

\date{}

\makeatletter
\newsavebox\pandoc@box
\newcommand*\pandocbounded[1]{%
  \sbox\pandoc@box{#1}%
  \Gscale@div\@tempa{\textheight}{\dimexpr\ht\pandoc@box+\dp\pandoc@box\relax}%
  \Gscale@div\@tempb{\linewidth}{\wd\pandoc@box}%
  \ifdim\@tempb\p@<\@tempa\p@\let\@tempa\@tempb\fi%
  \ifdim\@tempa\p@<\p@\scalebox{\@tempa}{\usebox\pandoc@box}%
  \else\usebox{\pandoc@box}%
  \fi%
}
\makeatother

\begin{document}

\maketitle

\begin{abstract}

\noindent Social contact surveys have established that mixing patterns differ substantially between age groups, but systematic differences in contact rates also exist between individuals within the same age group. Both forms of heterogeneity influence the potential for infectious disease spread, yet standard age-structured contact matrices capture only the former. We analyse empirical social contact survey data from France and Hong Kong with repeat measurements on the same participants. This enables us to partition the total variance in individual contact rates into three components: differences between age groups (5--10\% of total variance), stable differences between individuals within the same age group (30--40\%), and day-to-day variation within individuals (50--65\%). We use this decomposition to parameterise an augmented contact matrix model in which individuals are assigned an activity level drawn from a lognormal distribution, in addition to their age class. We calculate the basic reproduction number $R_0$ and the final epidemic size under this model and show that these depend on both the degree of heterogeneity between-individuals (after accounting for age) and an assortativity parameter governing the extent to which individuals preferentially contact others with a similar activity level. While between-individual heterogeneity can be estimated from repeat-measurement surveys, assortativity with respect to social activity cannot be directly inferred from contact data, as the activity levels of contacts are not recorded. We quantify how uncertainty of the estimated between-individual heterogeneity scales with survey sample size, providing design guidance for future social contact studies. Overall, our work offers two things: (1) a way to quantify the degree of heterogeneity between individuals in the same age group from empirical contact survey data; and (2) a method for incorporating the effects of this heterogeneity into infectious disease transmission models.

\end{abstract}


\newpage
\section{Introduction}\label{sec-Intro}

Heterogeneous mixing patterns in populations are a major determinant of infectious disease dynamics. The basic reproduction number $R_0$ depends on the full distribution of contact rates, including its variance and higher moments \cite{diekmann1990definition}, so even modest variation in who contacts whom and how many contacts different individuals have can substantially alter epidemic potential and the effectiveness of interventions. Two dimensions of contact heterogeneity are particularly relevant: assortative mixing by age, whereby individuals tend to contact others of similar age; and variation between individuals in their overall contact rate, whereby some people consistently have substantially more/less contacts than others \cite{mossong2008social,kretzschmar2009contact}. Age-structured contact matrices, estimated from social contact surveys, have become a standard tool for capturing age-assortative mixing \cite{wallinga2006using,mossong2008social,prem2017projecting,goodfellow2026social} and quantifying age-specific transmission dynamics \cite{harris2025simulating}. Individual-level variation in contact rates is a distinct additional source of heterogeneity, and accounting for it in epidemic models alters estimates of $R_0$ and final epidemic size \cite{andreasen2011final,danon2013social,montalban2022herd}

Age-structured transmission models are widely used to study population-level infectious disease dynamics. These models quantify heterogeneity in transmission between individuals using an age-structured transmission matrix which quantifies rates of contact between individuals based on the age groups to which each of the two individuals belong. Such matrices can be constructed using data from social contact studies and capture both differences in overall contact rates within different age groups, and patterns of contact between age groups \cite{mossong2008social,prem2017projecting,wallinga2006using}. Harris et al. \cite{harris2025simulating} showed that perception biases relating to the sociodemographic attributes of contacts in social contact surveys can skew the results of epidemic models.

Incorporation of age-structured contact patterns into a transmission model aims to achieve two main objectives: (1) explicit quantification of the different infection dynamics in different age groups (enabling analysis of age-specific trends and age-specific interventions); and (2) accurately representing heterogeneous mixing between individuals in the population.
The second objective is important because mis-estimation of heterogeneity in transmission can bias inferences about estimates of key epidemiological quantities, such as $R_0$, the final epidemic size and the herd immunity threshold, and hence the predicted impact of interventions such as vaccination or social distancing \cite{andreasen2011final,montalban2022herd}. 

While the first objective can be accomplished by use of age-structured contact matrices, the second objective will only be achieved if age explains much of the heterogeneity across the population. Mathematical analysis of social contact studies \cite{britton2025improving} indicates that this is not the case and that the majority of heterogeneity in contact rates is explained by factors other than age. However, no established framework exists for disentangling the sources of this unexplained heterogeneity, specifically, stable between-individual differences in contact rates versus day-to-day variation within individuals, or for incorporating this structure into epidemic models in a way that can be parameterised from social contact surveys.

Here we address this gap in an extended epidemic model, and apply our novel methods using data from two social contact surveys \citep{beraud2015french,kwok2018temporal} which have repeat observations on the same participants, allowing within- and between-individual variation to be separated. 
We derive expressions for the basic reproduction number $R_0$ and show how it depends on both the degree of between-individual heterogeneity within an age group and the unknown assortativity. Finally, we quantify the uncertainty in the estimated between-individual heterogeneity as a function of survey sample size, providing guidance on the design and analysis of future social contact studies.

\section{Methods}

\subsection{Data}

We use data from two social contact surveys that include repeat observations of the same participants, enabling within- and between-individual variance to be disentangled.

The \emph{French Connection} study \cite{beraud2015french} is a large population-based contact survey conducted in France between February and May 2012. A total of 1,755  participants recorded all contacts made on each of two consecutive study days using a structured paper diary, capturing contact age, sex, location, duration, and whether physical contact occurred. The survey was run in two waves, 278 participants took part in both, giving 2,033 participant-waves and 4,066 participant-days in total and the age, sex, and occupation of each participant were recorded.

The \emph{Hong Kong} study \cite{kwok2018temporal} is a longitudinal survey of 1,450 individuals from 857 households in Hong Kong, conducted between May 2012 and September 2013. Participants recorded contacts on up to four occasions across four study waves via telephone interview, capturing contacts by age (in 5 age bins: 0-4, 5-19, 20-39, 40-64, 65+ years), duration, location, and social setting. The age and sex of each participant were recorded.

The repeat measurement structure of both datasets allows estimation of within- and between-individual variance. Both datasets are publicly available.

\subsection{Partitioning of variation in contact rates}\label{sec:variance_partitioning}

We performed a variance partitioning analysis separately on each of the two datasets to quantify how much of the heterogeneity in total contact rates of participants in these two studies could be explained by age and other demographic variables, how much is due to consistent variations between individuals in the same demographic group, and how much is due to day-to-day variation within individuals.

To do this, we constructed generalised linear mixed effects models with fixed intercept, random effects given as random intercepts on categorical variables, a Poisson sampling distribution and observation-level random effects to capture overdispersion in contact rates relative to the Poisson assumption. These models included all participant-days as data, with the total number of contacts as the response variable and with a random effect on the unique participant identifier. All models were fitted with the {\em lme4} R package \cite{bates2015lme4}, using the adaptive Gauss--Hermite approximation with zero quadrature points (\texttt{nAGQ = 0}) for numerical robustness. In Hong Kong data, 26 participants (37 participant-days) with no recorded age were excluded from the models that include demographic variables.

We then fitted three models to explore the partitioning of variation in contact rates: the base model with no demographic variables; a model with a further random effect on the integer age (in years) of the participant; and a model with random effects on each available participant demographic variable: age, gender, and occupation (only available in the France study).

Following \citep{nakagawa2017coefficient} we computed the variance in log contacts from the variance parameter of these random effects, and combined the variance of the observation-level random effect with a trigamma approximation to the Poisson sampling variance on the log scale to quantify the total residual variance, which we attribute to day-to-day within-individual variance in log contacts.

\subsection{Statistical inference of between-individual contact heterogeneity}\label{sec:statistical_model}

We developed a statistical inference procedure to estimate the between-individual heterogeneity in contact rates, after accounting for the heterogeneity that can be explained by an age-structured contact matrix. As in the previous section, this analysis requires that the contact survey data contain repeat observations of individuals, in order to distinguish between-individual heterogeneity from within-individual heterogeneity. Whereas the analysis in Section \ref{sec:variance_partitioning} quantified heterogeneity in total contacts per participant, this analysis quantifies residual heterogeneity in contact rates, after accounting for the age of the participant and contact. We quantify this via a single parameter $\sigma$ which gives the standard deviation in the individual-level log contact rates, shared across all age bins.

We estimate this parameter using a two-stage procedure. In stage 1, we estimated an age-structured contact matrix from the contact survey data, using methods typically employed in epidemic modelling. In stage 2, we used those estimated contact rates as a fixed offset term in a subsequent statistical model fitted to the same data to estimate the between-individual variance $\sigma^2$, after accounting for age.

For stage 1, we used the R package {\em conmat} \cite{tierney2026conmat} to estimate an age-structured contact matrix, denoted $C_{i,j}^{(Age)}$, which represents the average daily number of contacts that an individual in age group $i$ has with individuals in age group $j$. We constructed a single-setting contact model with symmetrical features using the age population distribution of France in 2010 from World Population Prospects (accessed via the {\em socialmixr} R package \cite{socialmixr}). For contact observations where the contact age was given as an interval rather than an integer year age, we imputed the age uniformly at random within the specified interval (16,756 of 38,881 contacts). For the 127 contacts (0.3\%) with neither an exact age nor an interval, we imputed the age uniformly over the widest age interval used in the survey (0--99 years). We computed the age-structured contact matrix over single-year age bins, covering ages 0 to 90 years.

To estimate the variance $\sigma^2$ in individual log contact rates after accounting for age, we fit a Poisson random effect model for the number of contacts $x_{kjd}$ reported by individual $k$ of age $i(k)$ with individuals of age $j$ on  survey day $d$
\begin{equation} \label{eq:statistical_model}
x_{kjd} \sim \mathrm{Poisson}(\lambda_{kjd}), \qquad \ln(\lambda_{kjd})= b_0 + \ln(C_{i(k),j}^{(Age)}) + u_k + \epsilon_{kjd}
\end{equation}
where $b_0$ is an intercept, $u_k\sim N(0,\sigma^2)$ is the individual-level random effect and $\epsilon_{kjd}$ is a normally-distributed observation-level random effect capturing overdispersion in count data. The estimate of $\sigma^2$ is the quantity that is carried forward as the activity level heterogeneity parameter in the contact matrix model described in the next section.

We note that this two-stage approach is likely to underestimate uncertainty in $\sigma$, since the degrees of freedom used to estimate the age-structured contact rates are not accounted for in the second model. We considered an alternative approach of simultaneously estimating age-structured contact patterns and residual heterogeneity in a single statistical model: an extension of the generalised additive model used to estimate age-structured matrices by the conmat R package. However this was computationally prohibitive: the per-individual generalised additive model (GAM) required over 400,000 observations and 1,800 parameters, compared with around 9,000 observations and 57 parameters in conmat's pooled age-only model; an approximately 45,000-fold increase in compute time given the $O(np^2)$ cost of the GAM inference algorithm \citep{wood2015generalized}. The two stage method we propose also has the advantage that it can be used with any method for constructing an age-structured contact matrix.

\subsection{Modelling variation in contacts}\label{sec:contact_model}

Given an estimate of the between-individual heterogeneity in the total number of contacts, we developed a model that accounts for the variation in mean contact rate between age groups and the variation between individuals in the same age group. This model takes as inputs an aggregated age-only contact matrix $C_{i,j}^{(Age-group)}$ where $i$ and $j$ now index age bins at a lower resolution than the earlier integer-year matrix $C_{i,j}^{(Age)}$, and an estimate for the variance $\sigma^2$ in log activity level, constructed as described in Sec. \ref{sec:statistical_model}. The model produces an augmented contact matrix, which we denote $C_{i,j}(x,y)$, representing the mean number of daily contacts that an individual in age group $i$ and at quantile $x$ of the activity level distribution has with individuals in age group $j$ and with activity level quantile $y$. 

The model assumes that how people mix between different activity levels is the same for contacts between all pairs of age classes, so that the augmented contact matrix can be written in separable form:
\begin{equation} \label{eq:augmented_C}
C_{i,j}(x,y) = C_{i,j}^{(Age-group)} R(x,y)
\end{equation}
where $R(x,y)$ is a relative measure of the mean contact rate between an $x$-individual and $y$-individuals ($x$ and $y$ being activity level quantiles).  In reality, the shape of the distribution of activity levels may depend on age so the matrix may not be separable in general. However, since there is insufficient data to parameterise a more general model, this is a reasonable model simplification.

In Supplementary Material Section S1.1, we show how we constructed $R(x,y)$ such that the augmented contact matrix satisfies three conditions: (1) detailed balance conditions with respect to age and activity level; (2) consistency with the age-only matrix when aggregating over activity level; (3) ability to capture assortative mixing patterns with respect to activity level (see also \cite{lomas2026method}). 

In models where the population is stratified into discrete classes, assortativity is often represented via a greater propensity to contact individuals who are in the same class relative to individuals who are in a different class. However, for a model with discrete levels of a continuous underlying variable, such as age or activity level, this approach has the drawback that, as the discretisation becomes progressively finer, the number of individuals in the same class gets progressively smaller. Instead, we satisfy condition (3) by setting the relative propensity for two individuals to contact to be a continuously decreasing function $h(z)$ of the difference $z=|x-y|$ between their activity level quantiles. Here, we choose to use a Gaussian function, $h(z)=e^{-\alpha z^2}$ for some constant $\alpha\ge 0$, though we note that other functions are possible (see Supplementary Material Section S1.1 for details). In this model, $\alpha=0$ corresponds to proportionate mixing with respect to activity level while increasing values of $\alpha$ mean that people preferentially mix with others who have a similar activity level quantile. Note that assortativity with respect to activity level is independent from assortativity with respect to age, which is captured in the age-only matrix $C_{i,j}^{(Age-group)}$ and is estimated directly from the contact survey data. 

\subsection{Augmenting age-structured transmission models}

Numerical and simulation analyses of epidemic dynamics typically summarise contact patterns in a discrete contact matrix with a finite number of 'bins'. These bins index the rows and columns of the contact matrix, and correspond to a single population group in a transmission model.

Commonly, these bins represent age groups (individuals falling in a defined age range), and the contact matrix is an $n \times n$ age-structured contact matrix ($C_{i,j}^{(Age-group)}$) corresponding to these $n$ age bins. Analysts will typically select $n$ and the age bin limits to trade off model realism against computational complexity, which increases with $n$. They may also define specific age bins that align with biological understanding of transmission parameters, susceptibility, available data for parameterising the model, or with public health questions.

The model of variation in contacts defined above can be applied in discrete form to augment any user-defined discrete age-structured contact matrix by splitting each of the user's $n$ age bins into some number $m$ of activity sub-bins within that age band. This results in a model with $nm$ population groups, which can be straightforwardly implemented by replacing the $n\times n$ age-structured contact matrix with an $nm \times nm$ age/activity-structured contact matrix, and by applying any age-specific model parameters to all the activity sub-bins within the age bin. The resulting model analyses will then capture heterogeneity in contact rates between individuals in the same age group. After running analyses and computing epidemic quantities for these $nm$ population groups, these statistics can then be collapsed back into the original $n$ age bins by summing or averaging across those sub-bins to retrieve the age-specific model outputs.

\subsubsection*{Constructing age/activity contact matrices}

Because our model of contact patterns is multiplicative (i.e.\ the amount of heterogeneity is assumed not to depend on age), we can construct this augmented matrix with a Kronecker product between the $n \times n$ age-structured contact matrix $C^{(Age-group)}$ and an $m \times m$ activity-structured matrix of relative (i.e. multiplicative constants) contact rates $C^{(Activity)}$, which is a discretised version of the relative measure $R(x,y)$ that categorises individuals at a given activity quantile $x$ into one of the $m$ activity sub-bins (see Supplementary Material Section S1.1 for details).
In the resulting block-structured matrix, elements are given by the products of the elements of the two matrices via a discretised version of Eq. \eqref{eq:augmented_C}:
\begin{equation} \label{eq:discretised_C}
C_{(i,a),(j,b)} = C_{i,j}^{(Age-group)} C_{a,b}^{(Activity)}
\end{equation}

Note that we may obtain a model structured by activity but not age as a special case of Eq. \eqref{eq:discretised_C} by replacing the matrix $C^{(Age-group)}$ with a scalar representing the average number of daily contacts per person. We refer to this as the activity-only model.

\subsubsection*{Defining a minimal number of activity bins}

The number of population groups and therefore the computational cost of this augmented analysis scales with the number of activity bins $m$. To enable the practical application of this method, we therefore aim to choose the population fractions and activity levels (i.e.\ assumed values of $u_k$) for the $m$ activity bins in such a way that accurately represents the between-individual heterogeneity in contact patterns even with relatively small $m$. We can achieve this for a given $m$ using a Gaussian quadrature scheme on $u_k$ scaled with mean $0$ and standard deviation $\sigma$, with the quadrature node locations giving the activity level for all individuals in that bin, and the normalised weights giving the population fraction in that bin (see Supplementary Material sec. S2 for details). This approach provides a highly efficient representation of the heterogeneity: the dominant eigenvalue of the continuous operator can be accurately approximated with very few bins, even with a relatively large $\sigma$ (and therefore highly-skewed activity distribution). Supplementary Figures S1--S4 show some numerical experiments evaluating the number of bins required and comparing this approach with a scheme that places equal population fractions in each activity bin. We used $m=100$ activity bins for the activity-only model and $m=20$ for the combined age-activity model.

\subsection{Transmission dynamics}

We report two properties of the contact models described above: (i) the basic reproduction number $R_0$, which is calculated as the dominant eigenvalue of the contact matrix multiplied by the probability $\beta$ of transmission per contact; and (ii) age-specific attack rates for a compartment-based epidemic model, calculated using the R package {\em finalsize} \cite{finalsize}, which uses the methods developed in \cite{andreasen2011final,miller2012note,kucharski2014contribution,bidari2016solvability}. 

To investigate the effects of including heterogeneity in social activity level, we compared three cases.
\begin{enumerate}
    \item An age-only model with contact matrix $C_{i,j}^{(Age-group)}$, with probability $\beta$ of transmission per contact. We choose $\beta=0.1$ so that the age-only model has a basic reproduction number just above $1$ ($R_0=1.09$). 
    \item An age and activity-structured model with augmented contact matrix $C_{(i,a),(j,b)}$, with the same probability of transmission per contact as in (1).
    \item An age-only model with contact matrix $C_{i,j}^{(Age-group)}$, with an adjusted value of $\beta$ to give the same basic reproduction number $R_0$ as in case (2).
\end{enumerate}

We included case (3) to explore whether it is possible to correct for the omission of activity level heterogeneity by using an age-only model with an adjusted value of $\beta$ to give the correct value of $R_0$. 

We calculated point estimates of these quantities by fitting the above model to the full dataset, and 95\% bias-corrected and accelerated (BCa; \citep{efron1993introduction}) bootstrap confidence intervals from 1,000 bootstrap replicates, computed by cluster-resampling the data by participant (relabelling repeat samples of the same participant as different participants). For each bootstrap, we recomputed the random imputation of ages, estimated the age-structured contact matrix, and fitted the model in Eq. \eqref{eq:statistical_model} to estimate $\sigma$. The three cases listed above were then conducted on each bootstrap set of parameter estimates, before being pooled to compute the confidence intervals.

\subsection{Precision of $\sigma$ and survey sample size}\label{sec:sample_size}

To quantify how the precision of the estimated activity heterogeneity $\sigma$ depends on the size of a contact survey, we repeated the estimation procedure of Section \ref{sec:statistical_model} on subsamples of the France data. For each sample size $n \in \{100, 200, 300, 400, 600, 800, 1000, 1250, 1500, 1755\}$, we drew 100 samples of $n$ participants with replacement, keeping all study days of each sampled participant and relabelling repeat draws of the same participant as different participants. For each sample, we recomputed the random imputation of contact ages, re-estimated the age-structured contact matrix and refitted the model in Eq. \eqref{eq:statistical_model} to estimate $\sigma$. At $n=1755$ (the full sample), this is the participant bootstrap used for the confidence intervals above. We performed this analysis for the France data only, because the Hong Kong survey records contacts in five broad age bands rather than by individual contact age, which is not sufficient to fit the single-year age-structured contact matrix in stage 1.

\section{Results}

\subsection{Variance partitioning}

\begin{figure}
    \centering
    \includegraphics[width=\linewidth]{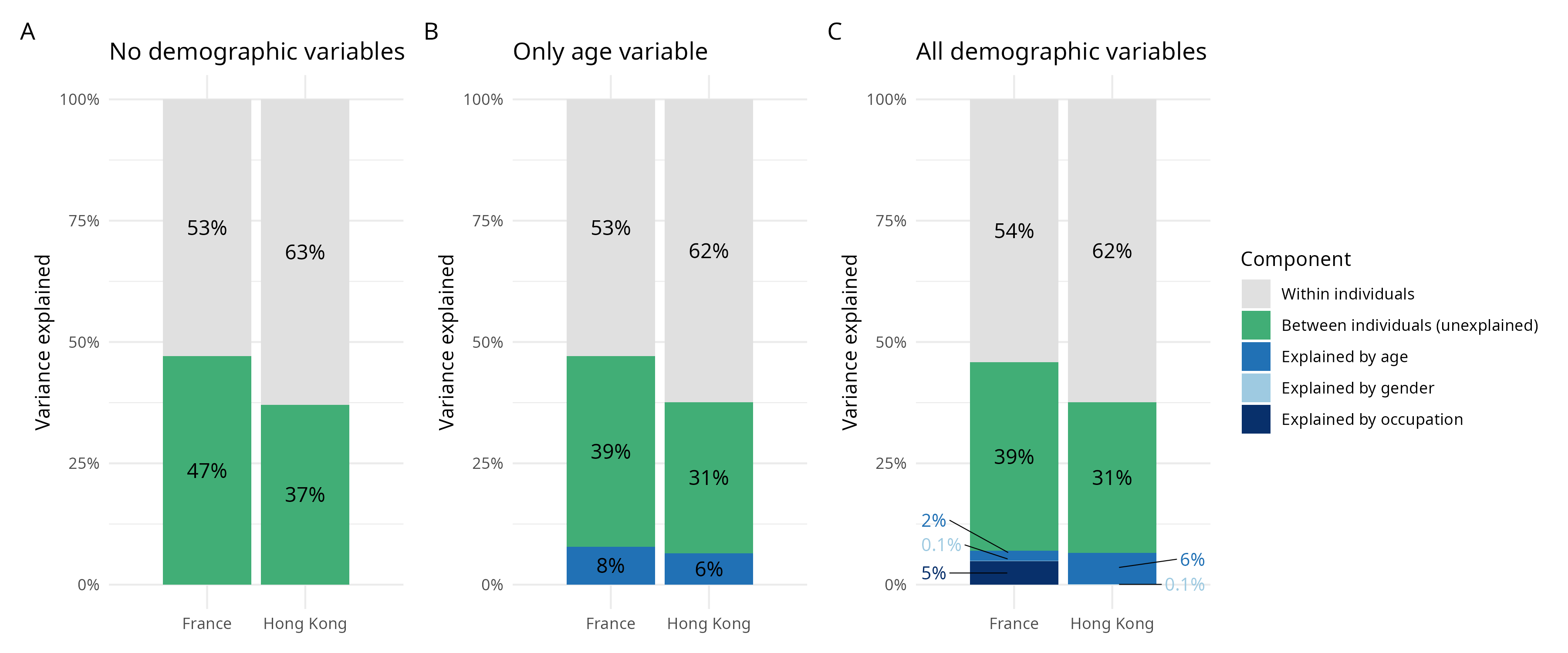}
    \caption{Partitioning of variance in daily log contact rates for participants in the France and Hong Kong social contact studies between within-individual variance (i.e.\ between repeat observations for the same individual, grey), between-individual variance explained by demographic variables (shades of blue and black), and between-individual variance that is not explained by demographic variables (green). Panels show partitioning from three models with different demographic variables: A) no demographic variables, B) only the age variable, and C) age, gender, and occupation (not available in Hong Kong data) variables.
    }
    \label{fig:variance_partition}
\end{figure}

Figure \ref{fig:variance_partition} shows the variance partitioning of log daily contact rates for the French and Hong Kong social contact survey data. More than half of the variance in daily contacts (53\% in France and 63\% in Hong Kong) is due to within-individual variance. We interpret this as unpredictable day-to-day variability in people's contact patterns. This is likely to be less important for epidemic dynamics than consistent variation from one individual to another, which is the main focus of this study. 

A significant fraction (37-47\%) of variance in contact rates is explained by consistent between-individual variability (so individuals show systematic differences in social activity). Age can explain only a small fraction of the variance (6-8\% of the total variance and 17\% of the between-individual variance). Adding additional demographic variables (gender and, in the France data, occupation) as covariates does not increase the fraction of between-individual variance that can be explained. Additional demographic variables either have little explanatory power (gender: 0.1\% in both studies), or are confounded with age and do not increase the amount of between-individual variance that is explained.

\subsection{Activity-only model}

We begin by exploring how the basic reproduction number $R_0$ and final epidemic size of the activity-only model (without age structure) depend on the level of activity heterogeneity $\sigma$ for a range of values of the assortativity parameter $\alpha$ from $\alpha=0$ up to $\alpha=40$. To help interpret the value of $\alpha$, note that under assortative mixing, the interaction strength between two individuals decays with the difference $d=\left|x_1-x_2\right|$ between their activity quantiles. The value of $d$ at which the interaction strength is 50\% of that for individuals having equal activity levels is $d_{50}= \sqrt{\ln(2)/\alpha}$, so for $\alpha=10$ this corresponds to $d_{50}=0.26$, while for $\alpha=40$ it corresponds to $d_{50}=0.13$.  Some examples of the activity level contact matrices $C_{a,b}^{(Activity)}$ constructed using this model are shown in Supplementary Figure S5 for $\sigma=0.4$ and various values of $\alpha$. 

\begin{figure}
    \centering
    \includegraphics[width=\linewidth]{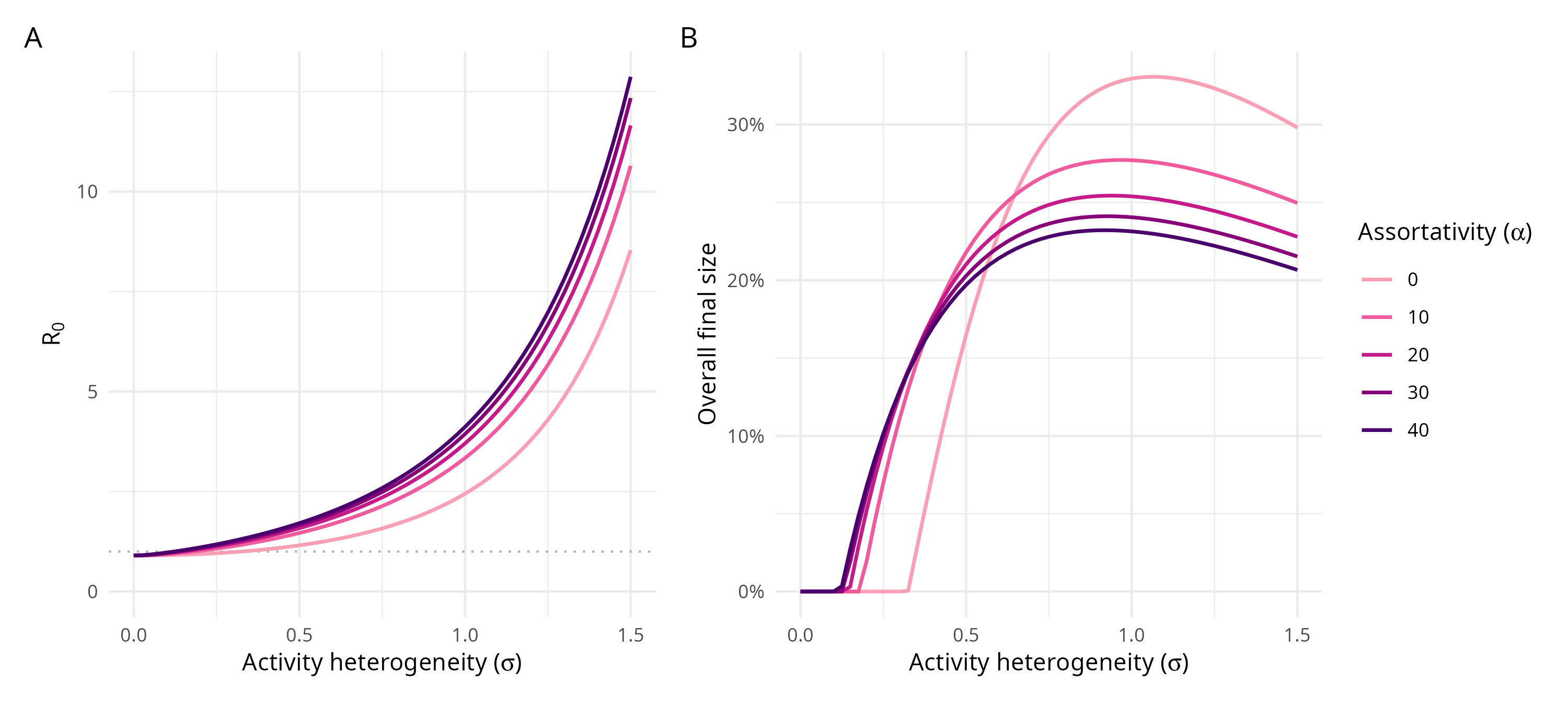}
    \caption{Effect of activity heterogeneity $\sigma$ on A) the basic reproduction number $R_0$ and B) final epidemic size for the activity-only model, with five levels of activity assortativity $\alpha$ (colours). At $\sigma=0$, we have $R_0=0.9$, and as $\sigma$ increases $R_0$ crosses 1 and final sizes become non-zero.}
    \label{fig:finalsize_vs_sigma}
\end{figure}

The basic reproduction number $R_0$ is an increasing function of both $\sigma$ and $\alpha$ (Figure \ref{fig:finalsize_vs_sigma}a).  A given combination of values of $\sigma$ and $\alpha$ always causes the same multiplicative increase in $R_0$ (by a factor equal to the dominant eigenvalue of the activity contact matrix) relative to the homogeneous (i.e. $\sigma=0$) case.

When the value of $R_0$ for the homogeneous model is below $1$, including sufficient heterogeneity $\sigma$ shifts the model above the epidemic threshold $R_0=1$. Higher levels of activity assortativity increase $R_0$ and therefore require lower levels of heterogeneity to reach the epidemic threshold (Figure \ref{fig:finalsize_vs_sigma}a). For epidemics that are only modestly above threshold, increasing assortativity increases final epidemic size. However, unlike $R_0$, final size is not always monotonically increasing with respect to either heterogeneity $\sigma$ or assortativity $\alpha$. Once $\sigma$ is sufficiently large, the final size becomes a decreasing function of both these parameters (Figure \ref{fig:finalsize_vs_sigma}b). Thus, high levels of heterogeneity are associated with high values of $R_0$ but with a final epidemic size that may be smaller than in the corresponding homogeneous model. This occurs because the epidemic initially spreads very rapidly in the high-activity part of the population, but the number of high-activity susceptibles is depleted relatively quickly and the epidemic cannot continue to spread in lower-activity groups. 

This is not a new observation, but rather a known property of epidemic models with heterogeneous contacts rates, which has been demonstrated in both compartment-based models \cite{andreasen2011final,montalban2022herd} and also network models with heterogeneous degree distributions \cite{pastor2001epidemic,may2001infection}. 
Supplementary Figure S6 shows analogous results when $R_0$ is held at a fixed value by reducing the per-contact transmission probability $\beta$ as $\sigma$ or $\alpha$ increases. 

\subsection{Combined age-activity model}

\begin{figure}
    \centering
    \includegraphics[width=\linewidth]{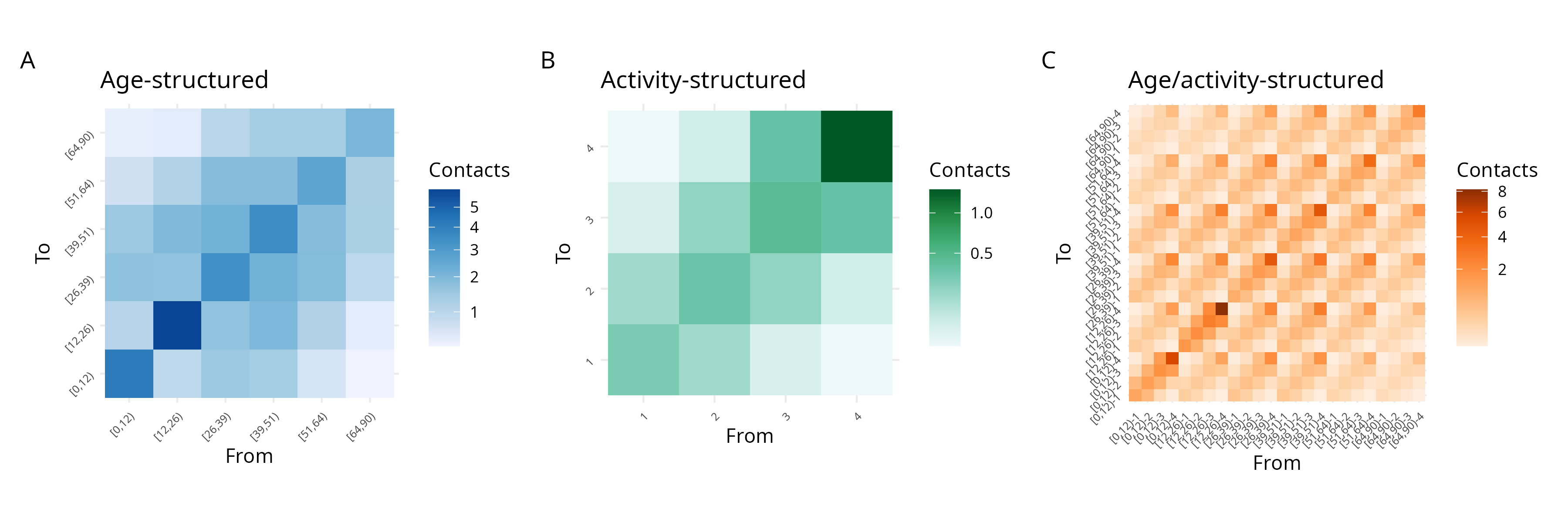}
    \caption{
    Illustration of age-, activity-, and age and activity-structured contact matrices for the France data. A) age-structured contact matrix estimated using {\em conmat}, B) activity-structured relative contact matrix (each element giving the ratio of the number of contacts in that bin to the number in the age-structured matrix), using the estimate of $\sigma$ after accounting for modelled age-structured contact patterns and setting $\alpha=10$. C) age/activity-structured contact matrix created by combining the age- and activity-structured contact matrices via a Kronecker product (block-multiplication), with each row/column corresponding to a cohort in a given age bin and activity bin. For clarity of visualisation, these contact matrices use approximately equal-sized bins and therefore are symmetric. In a numerical analysis unequal sized bins will more efficiently capture variation in contact patterns (see Supplementary Material sec. S2).
    }
    \label{fig:combining_contact_matrices}
\end{figure}

Figure \ref{fig:combining_contact_matrices} illustrates how our model combines an age-structured contact matrix (Fig.\ \ref{fig:combining_contact_matrices}a) with an activity-structured contact matrix (Fig.\ \ref{fig:combining_contact_matrices}b) to create an augmented contact matrix (Fig.\ \ref{fig:combining_contact_matrices}c) that captures the heterogeneous contact patterns with respect to both age and activity level. 

\begin{figure}
    \centering
    \includegraphics[width=\linewidth]{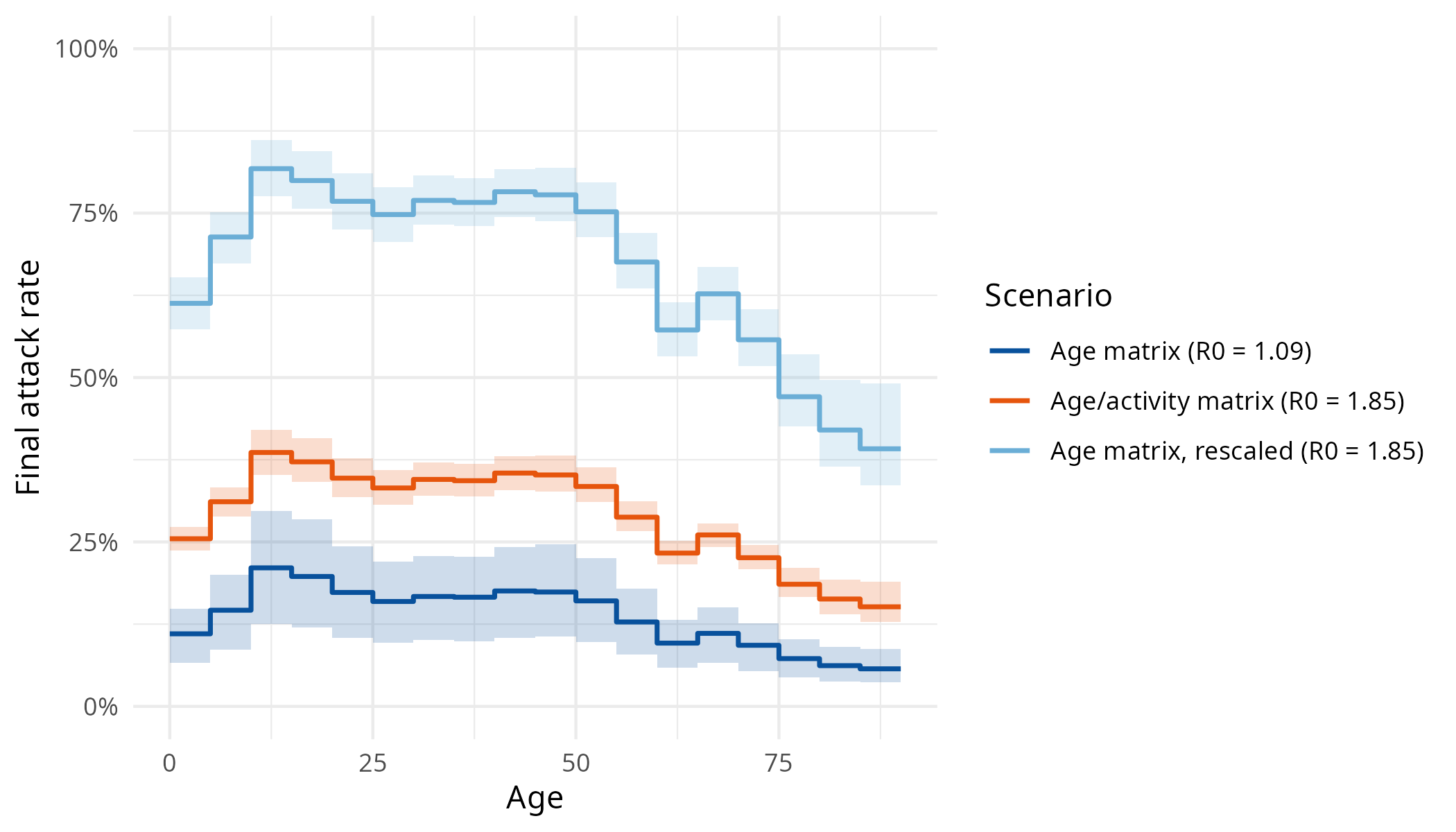}
    \caption{Final epidemic attack rates by five-year age bins using contact rates estimates from the France dataset, under three models of transmission: age-structured contact matrix with a per-contact transmission probability of $\beta = 0.1$ (dark blue); age/activity-structured contact matrix using the same value of $\beta$ and the estimated value of $\sigma$, setting $\alpha=10$ (orange); age-structured contact matrix, but setting $\beta$ such that the $R_0$ for this matrix matches that of the age/activity-structured matrix (light blue). The value of $R_0$ for each model is shown in the legend. Lines give the central estimate, shaded regions give 95\% bootstrap confidence intervals.}
    \label{fig:finalsize_by_age}
\end{figure}

We estimated the value of the activity heterogeneity parameter to be $\sigma=0.529$ (95\% CI $[0.51,0.56]$) in the France dataset. 
Figure \ref{fig:finalsize_by_age} shows age-dependent epidemic attack rates for the France model under different assumptions about activity level heterogeneity. 
In all scenarios, attack rates are highest among teenagers and young adults (as expected due to their higher average contact rates) and drop off among young children and over 50-year-olds. 

Accounting for heterogeneous activity levels with the estimated value of $\sigma$ more than doubles the overall final epidemic size relative to the homogeneous (age-only) model (compare dark blue and orange curves in Fig.\ \ref{fig:finalsize_by_age}).  Reducing the strength of activity assortativity $\alpha$ increases the final epidemic size, making the discrepancy with the homogeneous model even larger (see Supplementary Figure S7).

A large part of this difference between the heterogeneous and homogeneous models may be explained by the fact that the heterogeneous model has higher $R_0$ ($R_0=1.85$, 95\% CI [1.76-1.96]) than the homogeneous model ($R_0=1.09$, 95\% CI [1.05-1.14]). In practice, some of this discrepancy might be addressed through model calibration, i.e. a higher transmission coefficient may be chosen to provide the correct value of $R_0$ consistent with empirical observations of epidemic growth. To investigate whether this can compensate for neglecting heterogeneity, we also ran a homogeneous model with an adjusted value of $\beta$ so that $R_0$ matches the heterogeneous model (Fig. \ref{fig:finalsize_by_age}, light blue). Although this increases the final epidemic size, it is now much too high compared to the age-activity model, so this procedure risks overestimating the potential size of the epidemic. 

Note that Figure \ref{fig:finalsize_by_age} investigates a scenario where the homogeneous model has a value of $R_0$ that is slightly above $1$. As a result, an epidemic occurs in all scenarios. It is also possible that $R_0$ could be below $1$ in the homogeneous model but above $1$ in the heterogeneous model. Here, ignoring heterogeneity risks a completely incorrect prediction that an epidemic is not possible. 

\subsection{Precision of $\sigma$ and survey sample size}

\begin{figure}
    \centering
    \includegraphics[width=\linewidth]{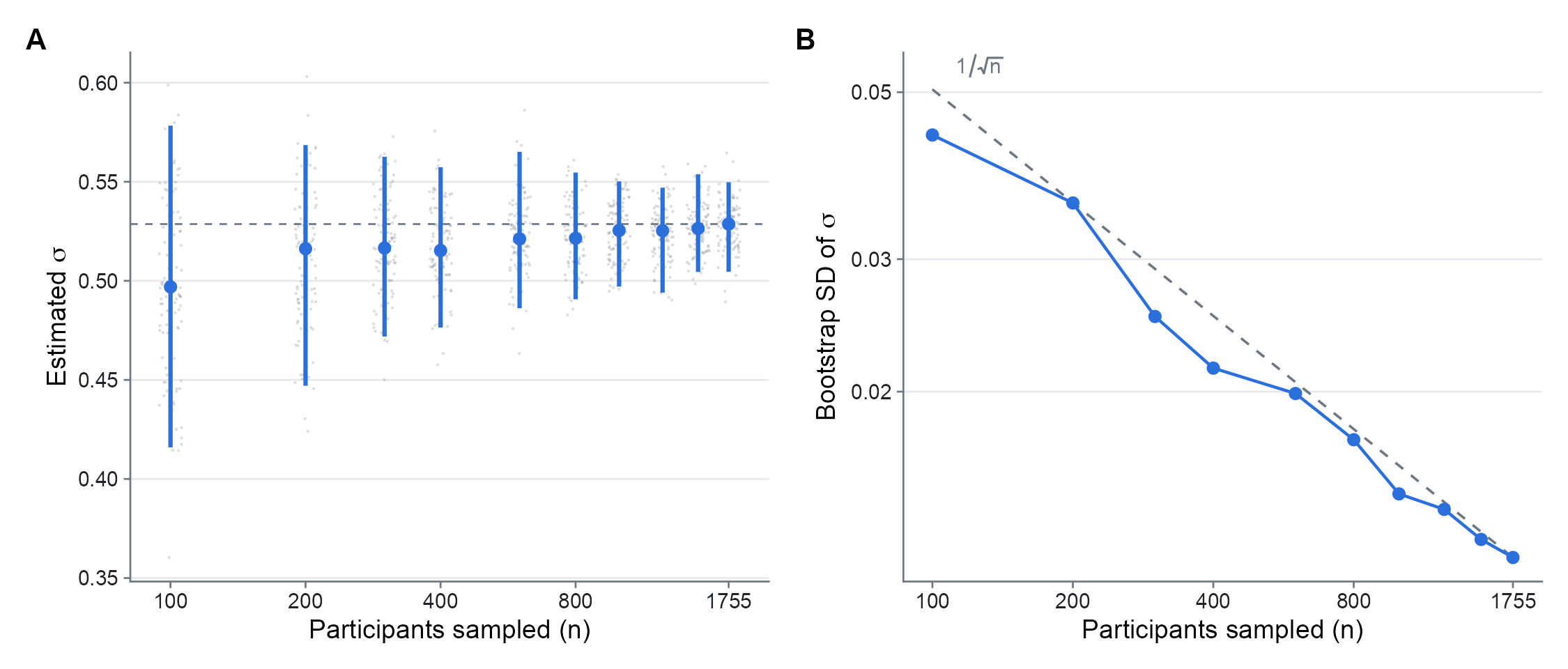}
    \caption{Precision of the estimated activity heterogeneity $\sigma$ against survey sample size for the France data. A) Estimates of $\sigma$ from 100 bootstrap samples of $n$ participants (grey points), with the median (blue points) and 95\% percentile interval (blue bars) for each $n$; the dashed line shows the median estimate for the full sample ($n=1755$). B) Standard deviation of the bootstrap estimates of $\sigma$ against $n$ (blue), with a reference line proportional to $1/\sqrt{n}$ passing through the full-sample value (dashed). The horizontal axes in A and B and the vertical axis in B use a logarithmic scale.}
    \label{fig:sigma_sample_size}
\end{figure}

Figure \ref{fig:sigma_sample_size} shows how the estimate of $\sigma$ from the France data depends on the number of participants $n$ in the survey. The standard deviation of the estimate falls from 0.044 with $n=100$ participants to 0.012 with the full sample of 1,755 participants, approximately in proportion to $1/\sqrt{n}$ (Fig.\ \ref{fig:sigma_sample_size}B). The 95\% interval for $\sigma$ has a width of 0.16 with 100 participants, falling to below 0.1 with 300 participants and to 0.05 with 1,000 participants. Estimates from small samples are also biased downwards: the median estimate is 0.497 with $n=100$ participants, 6\% below the full-sample estimate of 0.529, but within 2\% of the full-sample estimate for $n \geq 600$.

\section{Discussion}

This study aimed to test whether the age-structured contact matrices that support many infectious-disease transmission models adequately capture the heterogeneity in social contact behaviour relevant to epidemic outcomes. 
Using variance partitioning of contact-diary data from two independent, repeated-measurement social contact surveys, we found that day-to-day variability within individuals, rather than consistent differences between individuals, accounts for the largest share of variation in reported contact rates. This is consistent with previous work showing that contact networks are inherently dynamic rather than static \cite{read2008dynamic,bansal2010dynamic}. 
Conversely, age, along with other routinely collected demographic covariates, explains only a minor part of the remaining, consistent between-individual variation. The majority of between individual variation in contacts is hence unexplained systematic differences in social activity.

We introduced a model that adds an activity-level dimension to conventional age-structured contact matrices, governed by an activity level variance parameter and an assortativity parameter. 
Without age structure, the results from this activity level model are consistent with previous results \cite{britton2025improving} showing that increasing heterogeneity in a model, with a fixed per-contact transmission probability, always increases $R_0$, but can increase or decrease final epidemic size depending on the starting value of $R_0$ and which model parameters are held fixed. 
We showed that, for a mildly supercritical epidemic, adding empirically estimated levels of heterogeneity to an age-structured model increases both the basic reproduction number and the final epidemic size relative to an age-only model. 
This effect cannot be corrected only by recalibrating transmissibility. 
These results indicate that age-structured contact matrices, as constructed by convention, systematically miss an important and rarely measured source of transmission-relevant heterogeneity.

These findings point to social contact behaviour as an individual trait with a substantial component that the demographic categories typically used to stratify contact surveys (age, gender, occupation) do not capture. 
This agrees with previous work showing that individual-level variation in contact rates is a separate source of heterogeneity from age-assortative mixing \cite{mossong2008social,kretzschmar2009contact}, and that accounting for it in epidemic models changes estimates of $R_0$ and final epidemic size \cite{andreasen2011final,danon2013social,montalban2022herd}. 
Our results extend this work in two ways: first, by quantifying, using real survey data, how much of the variation in contact rates remains unexplained by measurable covariates; second, by showing, consistent with \cite{britton2025improving}, that the direction and size of heterogeneity's effect on $R_0$ and final size depend on which quantities (per-contact transmission probability or realised $R_0$) are held fixed when comparing models. 
This is consistent with recent work showing that the repetition structure of contacts is important for transmission \cite{loedy2024repetition} in addition to the overall rate. 

Consistent with our findings, a recent longitudinal German study using a similar variance-partitioning approach also found a substantial level of between-individual heterogeneity that was not explained solely by age. In contrast to our results, they found that between-individual variance (66\%) dominated over within-individual variance (34\%) \cite{xu2026intraindividual}; this may reflect their study period spanning the COVID-19 pandemic (April 2020 - December 2021), when non-pharmaceutical-interventions and other structural factors created more stable patterns of individual contact, while potentially widening the gap in contact rates between essential workers and the rest of the population.

Our results also challenge the implicit assumption in the standard use of age-structured contact matrices \cite{wallinga2006using,mossong2008social,prem2017projecting}, that age captures most of the heterogeneity relevant to transmission: once within- and between-individual variability are properly partitioned, that assumption does not hold up well.

This work offers two things: a diagnostic and a modelling tool. For a given contact survey, variance partitioning quantifies the amount of transmission-relevant heterogeneity that the widely used age-structured approach ignores. The activity-augmented contact matrix gives a practical way to bring that heterogeneity into standard age-structured transmission models without needing a fully individual-based simulation. 
This is important for computational epidemiology, because age-structured contact matrices are frequently used for scenario projections and outbreak risk assessments \cite{wallinga2006using,mossong2008social,prem2017projecting,goodfellow2026social}. Our results show that models based on these could systematically underestimate $R_0$ and epidemic size, particularly when $R_0$ is close to the epidemic threshold. 

Our study is subject to some limitations. Our estimation of contact heterogeneity considered only the total number of contacts an individual reports, not the structure of who contacts whom (beyond age), so our model does not capture the extent to which mixing is assortative with respect to variables other than age. We also did not jointly consider how assortativity interacts with age groups, treating the two as separable via a Kronecker combination for tractability.
The assortativity parameter $\alpha$ is not identifiable from either of our datasets and had to be varied over a plausible range rather than estimated directly, and our choice of the number and construction of age bins involves a bias--variance trade-off \cite{brookspollock2026sample}. 
These simplifications do not change our central conclusion that a substantial, consistent source of between-individual heterogeneity in contact rates goes unexplained by standard demographic covariates, since this result is consistent across two independent datasets, survey designs, and populations. All code and data underlying our analyses are publicly available \cite{github-repo,zenodo-link}.

Our subsampling analysis of the France data shows how precisely $\sigma$ can be estimated from a survey of a given size: sampling uncertainty in $\sigma$ decreases approximately as $1/\sqrt{n}$, and with 300 or more participants, each reporting contacts on two days, the 95\% interval for $\sigma$ spans less than $\pm0.05$, although estimates from samples of around 100 participants are biased slightly downwards (Fig.\ \ref{fig:sigma_sample_size}). By comparison, at least 1,000 participants are recommended for contact surveys used to estimate the reproduction number \cite{brookspollock2026sample}. For surveys of a similar size to those analysed here, sampling uncertainty in $\sigma$ is therefore small relative to the structural uncertainty arising from the unidentified assortativity parameter $\alpha$.

Our work also has implications for future contact survey design: our results suggest that investing in repeated measurements and better ways of capturing activity-level heterogeneity will yield more transmission-relevant data than adding further demographic covariates. Repeated measurements of at least a subsample of participants are necessary so that within- and between-individual variance can be separately identified, and the activity heterogeneity parameter, $\sigma$, can be estimated directly rather than assumed. Identifying the assortativity parameter $\alpha$ will need further methodological work, since current social contact surveys rarely collect information on whether the contacts of a sampled individual are high- or low-activity. Until then, models used for outbreak risk assessment should test how sensitive their conclusions are to plausible ranges of $\sigma$ and $\alpha$.

In conclusion, age-structured contact matrices capture only a small part of the consistent between-individual variation in contact rates that is relevant to transmission. Repeat-measurement contact surveys make it possible to disentangle remaining heterogeneity into systematic individual activity differences between individuals, and within-individual variation. The activity-augmented contact matrix offers a practical way to include the former in standard age-structured transmission models, where it changes both $R_0$ and final epidemic size in ways that recalibrating transmissibility alone cannot correct. Surveys of a few hundred participants, each reporting contacts on at least two days, are sufficient to estimate the level of this heterogeneity with useful precision, so collecting repeat measurements routinely would allow it to be built into future models.

\section*{Data availability statement}
Data and code to reproduce the results in this article are publicly available in a GitHub repository \cite{github-repo,zenodo-link}.

\section*{Author contributions}
Conceptualisation: all. Formal analysis: TB, MP. Investigation: LD, NG. Methodology: all. Software: LD, NG, MP.  Visualization: LD, NG. Writing -- original draft: all. Writing -- review and editing: all.

\section*{AI disclosure}
We used generative AI tools to help write and review analysis code, and ensure that the methods in the text matched the implementation in the code. Claude Code (Anthropic), running the  Sonnet 4.6 model, translated the original MATLAB implementations of the continuous activity-based contact matrix models (kernel calculation, and the assortative and proportionate mixing matrices) into R, and Opus 5.5 drafted the bootstrap code and code to produce figures from data. We checked the translated functions against the MATLAB originals, including detailed-balance checks on the resulting matrices. The authors checked every problem AI identified before making corrections. AI tools were not used to generate scientific questions, alter data or to produce figures. The authors take full responsibility for the code, analyses and text.

\section*{Funding statement}
T.B. is grateful to the Swedish Research Council (grant 2025-06695). M.J.P. was supported by the Marsden Fund (24-UOC-020) and Te Niwha Infectious Diseases Research Platform, co-hosted by PHF Science and the University of Otago and provisioned by the Ministry of Business, Innovation and Employment, New Zealand (TN/P/24/UoC/MP). L.D. gratefully acknowledges the support of the UK Research and Innovation AI programme of the Engineering and Physical Sciences Research Council, AI for Collective Intelligence Research Hub (EPSRC grant EP/Y028392/1) and the National Institute for Health Research, Health Protection Research Focus Award in Vaccines at the University of Bristol. N.G. is supported by the Stan Perron Charitable Foundation and an NHMRC Investigator Grant (2041810).

\section*{Acknowledgements}
We thank the organisers and participants of the workshop ``Analysis and modelling for the design of future epidemic surveillance systems'' (Centre International de Rencontres Math\'ematiques, Aix-Marseille Universit\'e, 28 April–2 May 2025) for valuable discussions and feedback that helped shape this work. We thank Ellen Brooks-Pollock for comments on the sample size analysis. 

\bibliography{references}

\clearpage
\setcounter{section}{0}
\setcounter{figure}{0}
\setcounter{table}{0}
\setcounter{equation}{0}
\renewcommand\theequation{S\arabic{equation}}
\renewcommand\thefigure{S\arabic{figure}}
\renewcommand\thetable{S\arabic{table}}
\renewcommand\thesection{S\arabic{section}}
\renewcommand\theHequation{S\arabic{equation}}
\renewcommand\theHfigure{S\arabic{figure}}
\renewcommand\theHtable{S\arabic{table}}
\renewcommand\theHsection{S\arabic{section}}
\begin{center}
{\LARGE Supplementary Material}
\end{center}

\section{Additional methododology}

\subsection{Modelling variation in contacts}

Suppose that each individual in the population belongs to one of $n_{age}$ discrete age groups and is at some quantile $x\in[0,1]$ on a continuous activity level spectrum. We define a parameterized model for the augmented contact matrix, which we denote $C_{i,j}(x,y)$.  Here, $C_{i,j}(x,y) \delta y$ is the mean number of (daily) contacts that an individual in age group $i$ and at quantile $x$ of the activity level distribution has with individuals in age group $j$ and with activity level quantile in $[y,y+\delta y]$, where, $i,j\in \left\{1,2\ldots, n_{age}\right\}$ and $x,y\in[0,1]$.  We use the convention that subscripts denote discrete indices whereas arguments denote continuous variables. 

We assume that how people mix between different activity levels is the same for contacts between all pairs of age classes, so that the augmented contact matrix can be written in separable form:
$$
C_{i,j}(x,y) = C_{i,j}^{(Age-group)} R(x,y)
$$
Above, $C_{i,j}^{(Age-group)}$ is the traditional contact matrix estimated from social contact studies containing different age groups, and represents the mean daily number of contacts that an individual in age group $i$ was with individuals in group $j$. The quantity $R(x,y)$ is a relative measure of the mean contact rate between an $x$-individual and $y$-individuals. In reality, the distribution of activity levels may depend on age so the matrix may not be separable in general. However, since there is insufficient data to parameterise a more general model, this is a reasonable model simplification.

We construct a model for $R(x,y)$ that satisfies three key criteria: (1) detailed balance conditions with respect to age and activity level; (2) consistency with the age-only matrix when aggregating over activity level; (3) ability to capture assortative mixing patterns with respect to activity level. 

{\bf 1. Detailed balance.} The age-only contact matrix must satisfy the detailed balance condition $N_i C_{i,j}^{(Age-group)} = N_j C_{j,i}^{(Age-group)}$. Since $x$ represents the quantile of the activity level distribution, the proportion of the population of any given age group with activity level in $[x,x+\delta x]$ is always $\delta x$. As a consequence, when considering detailed balance with respect to acitivity level, we do not need to include weights corresponding to different group sizes: the augmented contact matrix $C_{(i,j)}(x,y)$ will satisfy detailed balanced provided $R(x,y)$ is symmetric with respect to $x$ and $y$. 

We want the augmented contact matrix $C_{i,j}(x,y)$ to have the property that, when aggregated over activity levels, it reduces to the age-only contact matrix. This requires that 
    \[
    \iint C_{i,j}(x,y) \ dx \ dy =  C_{i,j}^{(Age-group)}, \qquad \textrm{for all } i,j
    \]
    which is equivalent to the condition $\iint R(x,y)\ dx \ dy=1$.

{\bf 2. Aggregation consistency.} The total contact rate of an individual in age group $i$ and activity quantile $x$ with individuals in age group $j$ of all activity levels is $C_{i,j}^{(Age-group)} \int R(x,y) \ dy$. 
Hence $\int R(x,y) \ dy$ should equal the activity level of an individual at quantile $x$, which we denote $v(x)$. Note that $v(x)$ is equivalent to the inverse cumulative distribution function for the activity level distribution. The condition $\iint R(x,y) \ dx \ dy=1$ requires that the mean of this distribution is equal to $1$. Hence $v(x)$ represents the activity level at quantile $x$ relative to the mean activity level. 

{\bf 3. Assortative mixing. } Finally, we want the model to be able to capture assortative mixing patterns with respect to activity level. Note that this is independent of any assortativity with respect to age, which is captured by the age matrix $C_{i,j}^{(Age-group)}$. To this end, we want $R(x,y)$ to contain a factor of $h(x-y)$ for some even function $h(.)$. If $h(z)=1$ for all $z$ then we have proportionate mixing with respect to activity level. 
If $h(z)$ is a monotonically decreasing function of $|z|$ then mixing is assortative with respect to activity level, meaning that individuals preferentially mix with other individuals of a similar activity level quantile.  
In principle, $h(z)$ could also be a monotonically increasing function of $|z|$, which would describe disassortative mixing, where individuals prefer contacts of different activity levels. However, this is rare in applications so we do not consider this further.

The above three requirements motivate us to define $R(x,y) = g(x)g(y)h(x-y)$ for some function $g(\cdot)$. This choice is clearly symmetric provided that $h(\cdot)$ is an even function. We require that $\int R(x,y) \ dy = v(x)$, which is satisfied if and only if
\begin{equation} \label{g(x)}
  g(x) =\frac{v(x)}{ \int g(y) h(x-y) dy}   
\end{equation}

There is no explicit solution to this fixed point equation, but $g(\cdot ) $ can be approximated with arbitrary precision as follows. Start by setting $g^{(0)}(x)=1$ and calculate $g^{(n+1)}(x)$ from $g^{(n)}(x)$ by fixed point iteration:
$$
g^{(n+1)}(x) =\frac{v(x)}{ \int g^{(n)}(y) h(x-y) \ dy} 
$$
The iteration is repeated until $\sup_x |g^{(n+1)}(x)- g^{(n)}(x)|\le \epsilon$ for some convergence tolerance $\epsilon>0$.

Our parametric model for the augmented contact matrix is therefore 
\begin{equation} \label{eq:supp_augmented_C}
  C_{i,j}(x,y) = C_{i,j}^{(Age-group)} g(x)g(y) h(x-y),  
\end{equation}
where $g(\cdot)$ is defined by Eq. \eqref{g(x)}. 

Note that in the proportionate mixing case (i.e. when $h(z)=1$ for all $z$), the augmented contact matrix reduces to
\begin{equation}
  C_{i,j}(x,y) = C_{i,j}^{(Age-group)} v(x)v(y)
\end{equation}

In the special case where the model is not age-structured ($n_{age}=1$), we have 
\[
C(x,y) = \bar{C} v(x)v(y)
\]
where $\bar{C}$ is the average number of daily contacts per person.
This defines a next-generation operator $K$ on the continuous activity level variable $x$:
\[
Kf(x) = \frac{\bar{C} p}{\gamma} \int v(x)v(y)f(y) \ dy
\]
where $p$ is the probability of transmission given contact between an infectious and a susceptible individual, and $1/\gamma$ is the mean infectious period. This next generation operator has eigenvalue
\[
\lambda = \frac{\bar{C}p}{\gamma} \int v(y)^2 dy = \frac{Cp}{\gamma} \langle v^2 \rangle
\]
This is equivalent to the well-known expression for the basic reproduction number $R_0$ in terms of the second moment $\langle v^2\rangle$ of the relative contact rate distribution (see Refs. 1 and 25 of main text). 

\subsubsection*{Activity level discretisation}
For computational purposes, we discretise the continuous activity level distribution into $m$ activity level classes. We use $\pi_a$ to denote the fraction of the population in the $a^\mathrm{th}$ class, such that $\sum_{a=1}^{n_{act}} \pi_a = 1$. We use $v_a$ to denote the activity level in the $a^\mathrm{th}$ class and $x_a$ to denote the activity quantile of the $a^\mathrm{th}$ class. The classes could be equally sized, in which case $\pi_a=1/n_\mathrm{act}$, but this is not a requirement.  
We define a discrete version of the augmented contact matrix, which we denote $C_{(i,a),(j,b)}$, representing the (daily) number of contacts that an individual in age group $i$ and activity class $a$ has with individuals in age group $j$ and activity class $b$. By discretising Eq. \eqref{eq:augmented_C}, we obtain
\[
C_{(i,a),(j,b)} = C_{i,j}^{(Age-group)} g_a g_b h(x_a-x_b),
\]
where $g_a$ solves the fixed point equation
\[
g_a = \frac{v_a}{ \sum_{b=1}^{n_\mathrm{act}} \pi_b g_b h(x_a-x_b)},
\]
arising from the approximation 
\[
\int g(y)h(x-y)\,dy \approx \sum_b \pi_b g_b h(x_a - x_b)
\]
In practice, convergence is accelerated by using a damped update 
\[
g_a^{(n+1)} = (1-\rho)\,g_a^{(n)}  + \rho\,v_a/\sum_{b=1}^{n_{act}} \pi_b g_b^{(n)} h(x_a-x_b)
\]
with $\rho = 0.5$.      

The choice of class boundaries and weights $\{\pi_a\}$ affects how accurately the discretised matrix approximates the continuous model, particularly its dominant eigenvalue. We compared three schemes: equally-sized quantile classes, equally-sized quantile classes with numerically integrated within-class means, and Gausssian quadrature points with associated weights. Gaussian quadrature converges most rapidly with increasing $m$ and is used throughout the analysis (see Supplementary Material sec. ~S2 for details).

\subsubsection*{Contact model parameterisation}

In principle, any non-negative valued distribution could be used to model activity levels. In practice, we use a log-normal distribution with variance parameter $\sigma^2$ equal to the individual variance $\sigma_\mathrm{ind}^2$ in log contact rates estimated from the empirical social contact survey date as described in Sec. 2.2 of the main article. We refer to $\sigma$ as the activity level heterogeneity.

For the assortativity kernel $h(.)$, we use a Gaussian function defined by $h(z)=e^{-\alpha z^2}$. When $\alpha=0$, we have proportionate mixing. Larger values of the parameter $\alpha$ correspond to a stronger tendency for individuals to mix preferentially with other individuals of a similar social activity quantile. Note that other choices for the assortativity kernel, such as a Laplace kernel, are possible but we do not investigate these here. 
Information to inform the value of $\alpha$ is not available in traditional social contact studies. Hence we investigate how the model behaves as the value of $\alpha$ is varied. 

\section{Comparing activity level binning
schemes}\label{comparing-binning-schemes-for-summarising-the-activity-level-distribution}

The computational efficiency of the proposed method in a real-world
analysis relies on the ability to represent the population distribution
of activity levels in a comparatively low number of bins. Specifically,
we aim to rapidly converge on the true dominant eigenvalue for a
population, as the number of bins increases. We find that defining bin
sizes and activity levels according to a Gaussian quadrature scheme
achieves a good level of convergence, and outperforms using evenly-sized
bins and setting the bin activity level to the bin mean.

Here we illustrate the differences between these two alternative binning
methods, both visually and in terms of representing the mean and
variance of the distribution, and then demonstrate that the Gaussian
quadrature scheme converges on the true eigenvalue considerably more
quickly than the evenly-sized bins approach.

The three binning methods we consider are defined as follows.

\paragraph{Quantiles with midpoint
activity}\label{quantiles-with-midpoint-activity}

Define bins of equal population size by defining evenly-spaced quantiles
of the distribution over activity levels, and set the activity level for
each bin to the value of the distribution at the bin's midpoint quantile
(the inverse cumulative distribution function evaluated at that
midpoint).

\paragraph{Quantiles with mean
activity}\label{quantiles-with-mean-activity}

Define bins of equal population size in the same way (up to some maximum
quantile less than 1), but set the activity level for each bin to its
mean, computed by numerical integration via one dimensional adaptive
quadrature over the activity range of the bin, rather than to the bin
midpoint value.

\paragraph{Gaussian quadrature scheme}\label{gaussian-quadrature-scheme}

Define bins of unequal size according to the nodes of a Gaussian
quadrature scheme, with activity levels given by the node locations, and
population fractions given by the normalised weights.

\paragraph{Illustrating the binning
schemes}\label{illustrating-the-binning-schemes}

First, we illustrate how the binning schemes place their bins relative
to the target distribution (Figure S1). For each scheme we use 7 bins
and set \(\sigma = 0.5\). Figure S1(A) shows the target lognormal
density of activity levels, corresponding to our model of activity
levels. Figure S1(B)--(D) show the bin activity levels (points) and
population fractions (vertical stems) for the quantile-midpoint,
quantile-mean, and Gaussian quadrature schemes respectively.

\begin{figure}

\centering{

\pandocbounded{\includegraphics[keepaspectratio]{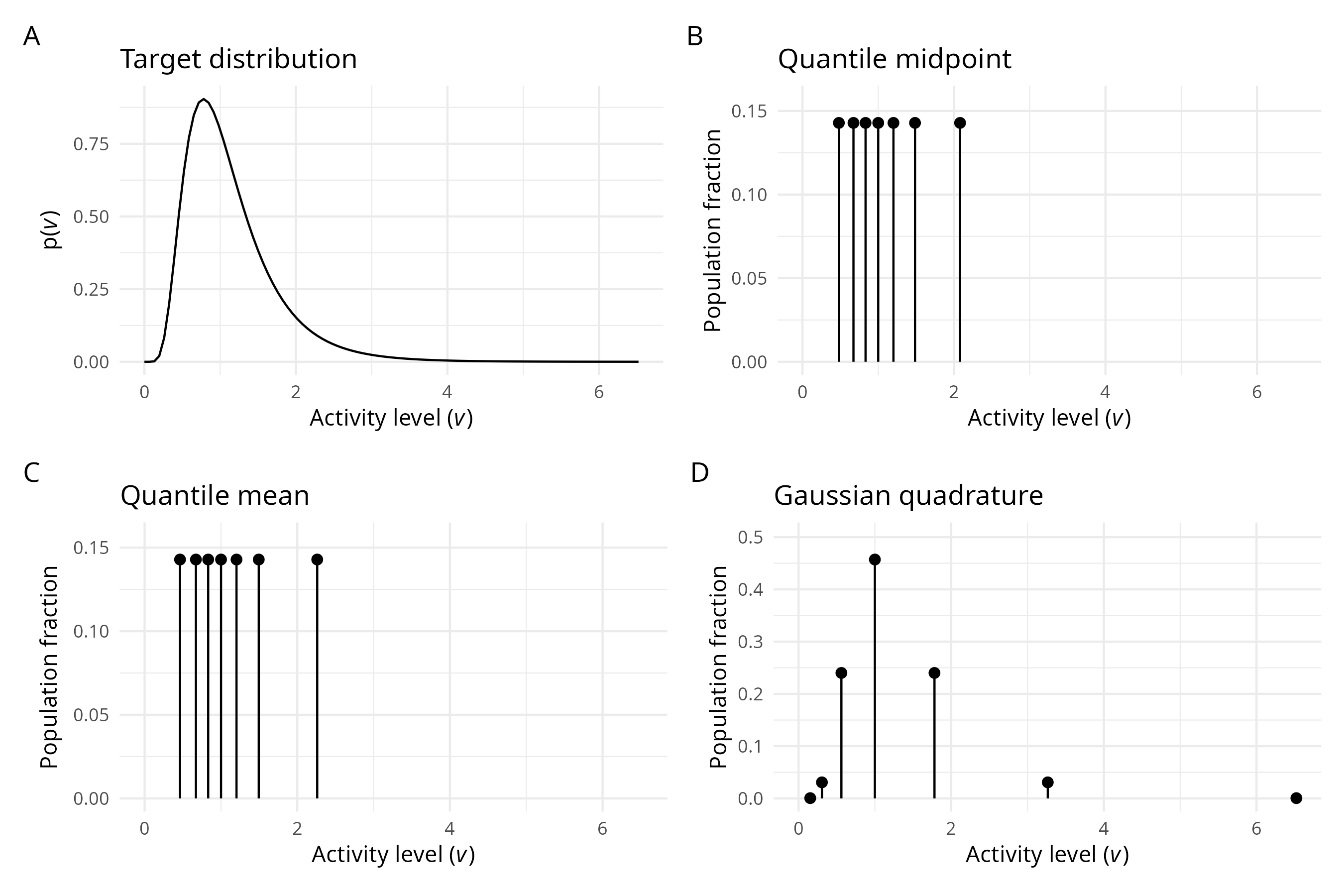}}

}

\caption{\label{fig-binning-illustration}Placement of bins by the three
schemes relative to the target distribution, using 7 bins and
\(\sigma = 0.5\). (A) the target lognormal density of activity levels.
(B)--(D) the bin activity levels (points) and population fractions
(vertical stems) for the quantile midpoint (B), quantile mean (C), and
Gaussian quadrature (D) schemes respectively.}

\end{figure}%

The Gaussian quadrature scheme is able to place bins much further into
the two tails of the distribution than either evenly-sized-bin scheme
(quantile midpoint and quantile mean). Whilst few individuals would have
activity levels in these tails, those that do (particularly at the upper
tail) contribute significantly to disease transmission (and therefore to
the dominant eigenvalue). The two evenly-sized-bin schemes place their
bins at the same quantiles of the lognormal activity level distribution;
they differ only in the representative activity level assigned to each
bin (the bin midpoint value versus the bin mean), with the midpoint
value falling below the mean within each bin for this right-skewed
distribution.

\paragraph{Approximating the
distribution}\label{approximating-the-distribution}

Next we assess the ability of each binning scheme to approximate the
first two moments of the true distribution, by computing numerical
approximations to the mean and standard deviation of the distribution
over activity levels using each of the binning schemes as a quadrature
scheme. We vary the number of bins or each scheme and compare the
approximations to the mean and variance against the truth, for three
values of \(\sigma\) (Figure S2).

\begin{figure}

\centering{

\pandocbounded{\includegraphics[keepaspectratio]{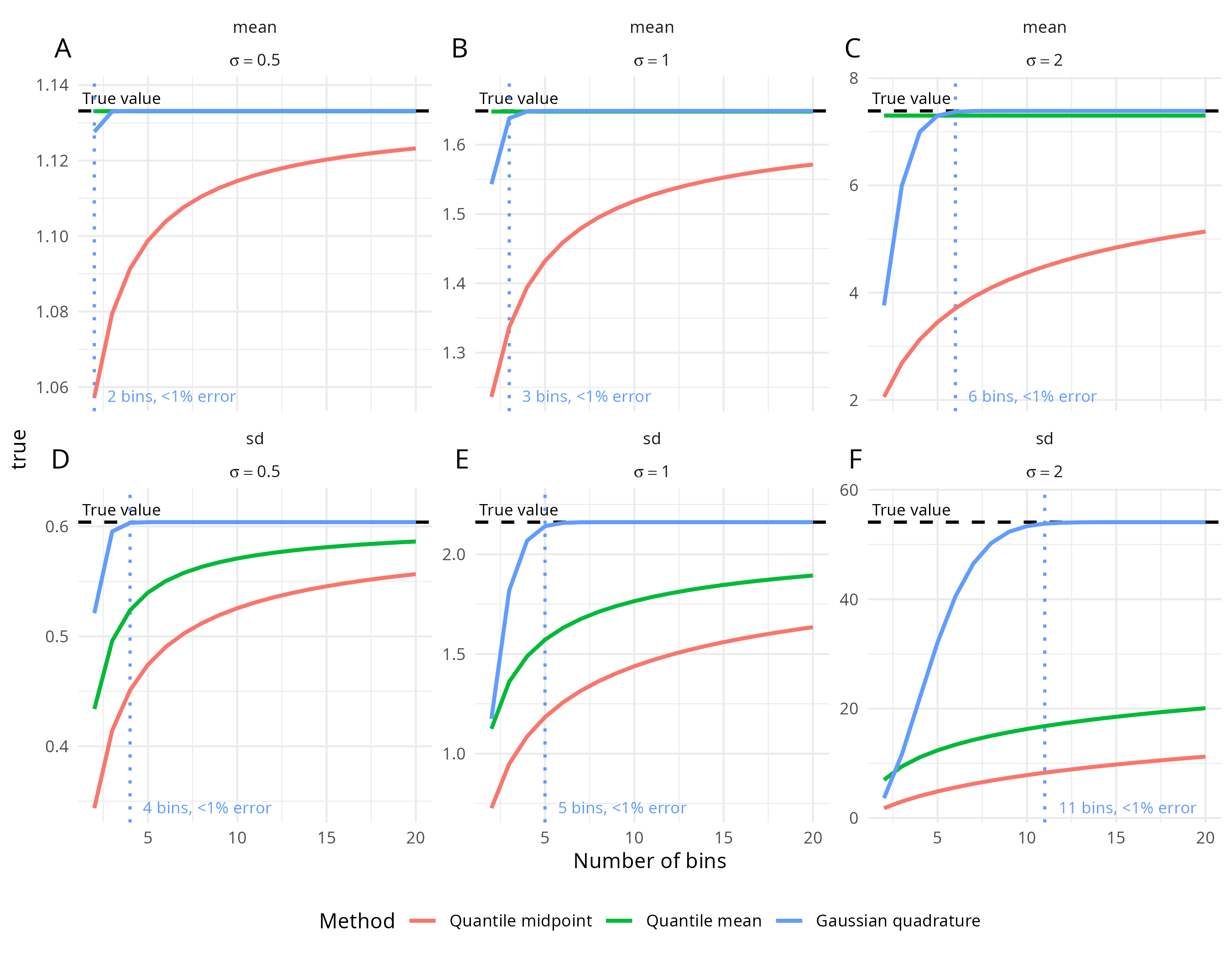}}

}

\caption{\label{fig-binning-moments}Convergence of each binning scheme
to the mean (A)--(C) and standard deviation (D)--(F) of the
activity-level distribution as the number of bins increases, at three
values of \(\sigma\) (A, D: \(\sigma = 0.5\); B, E: \(\sigma = 1\); C,
F: \(\sigma = 2\)). Horizontal dashed lines show the true values;
vertical dotted lines mark the fewest bins at which the Gaussian
quadrature estimate is within 1\% of the truth.}

\end{figure}%

The quantile midpoint scheme underestimates the mean (since the midpoint
value of each bin lies below its mean for this right-skewed
distribution), and converges very slowly to the true estimate of the
standard deviation as the number of bins increases. The quantile mean
scheme approximates the mean well regardless of the number of bins
(since the mean of the numerically integrated bin means is a very good
approximator of the distribution mean), but likewise converges very
slowly to the true standard deviation. By contrast, the Gaussian
quadrature scheme converges rapidly and consistently to both the mean
and standard deviation. Even with a very large value of \(\sigma\)
(\(\sigma=2\) corresponds to more than a 50-fold difference in activity
levels at the 97.5th and 2.5th quantiles of the distribution), the
Gaussian quadrature scheme accurately approximates the standard
deviation (to within 1\% of the true value) with only 11 bins. By
comparison, both evenly-sized-bin schemes significantly underestimate
the standard deviation (by a factor of more than 2) even with double the
number of bins.

\paragraph{Approximating the dominant eigenvalue (proportionate
mixing)}\label{approximating-the-eigenvalue}

We now assess the ability of each binning scheme to accurately estimate
the eigenvalue of the activity-only contact matrix constructed from this
distribution under proportionate mixing (i.e.~\(\alpha=0\)), again for
the same three values of \(\sigma\) (Figure S3).

\begin{figure}

\centering{

\pandocbounded{\includegraphics[keepaspectratio]{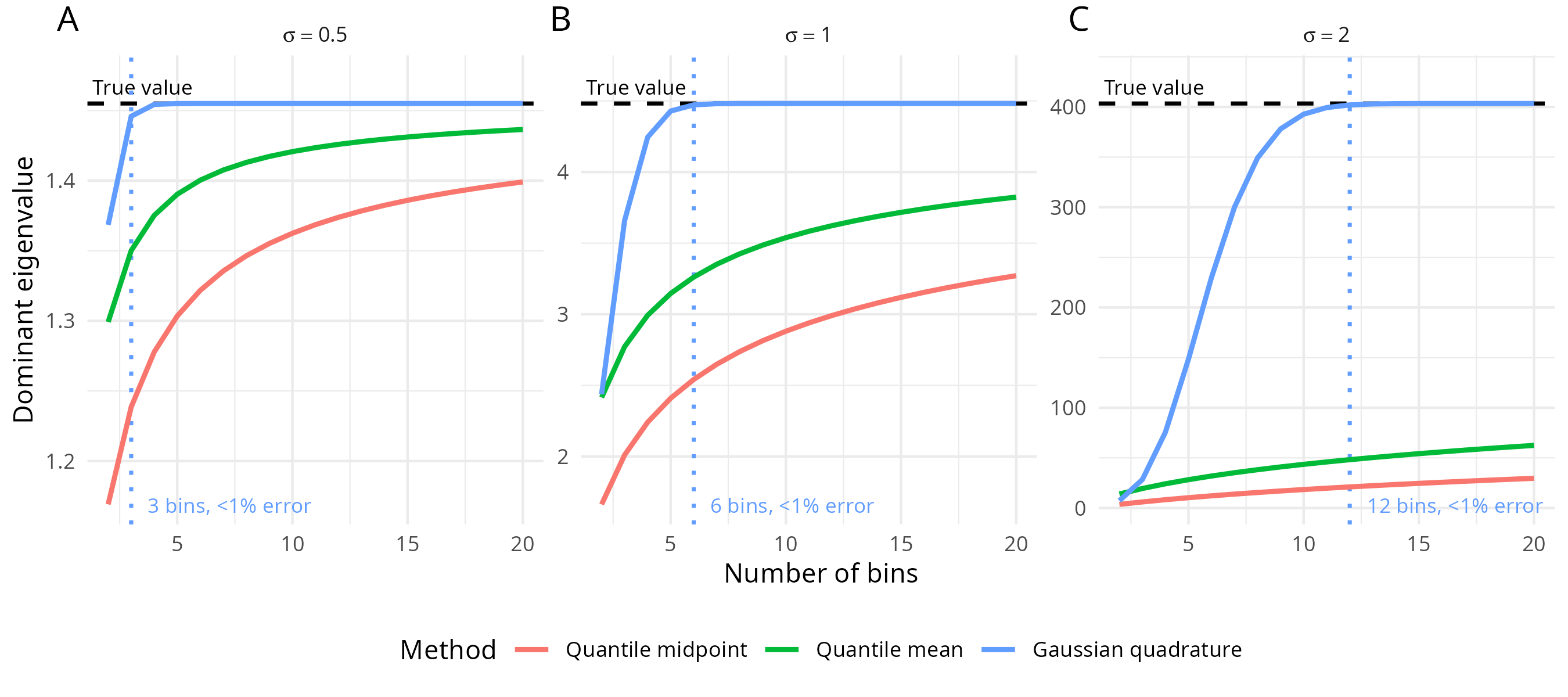}}

}

\caption{\label{fig-binning-eigenvalue}Convergence of each binning
scheme to the dominant eigenvalue of the activity-only contact matrix
under proportionate mixing as the number of bins increases, at three
values of \(\sigma\) (A: \(\sigma = 0.5\); B: \(\sigma = 1\); C:
\(\sigma = 2\)). Horizontal dashed lines show the true dominant
eigenvalue; vertical dotted lines mark the fewest bins at which the
Gaussian quadrature estimate is within 1\% of the truth.}

\end{figure}%

Across all values of \(\sigma\), the Gaussian quadrature scheme
converges on the true dominant eigenvalue of the activity-only contact
matrix far more quickly than either evenly-sized-bin scheme (quantile
midpoint and quantile mean). Even with the very large value of
\(\sigma=2\), 12 bins are sufficient to approximate the eigenvalue to
within 1\%. With \(\sigma=0.5\) (close to the estimate for the France
data), 3 bins are sufficient to achieve the same high level of accuracy.

\paragraph{Approximating the dominant eigenvalue (assortative
mixing)}\label{convergence-under-assortative-mixing}

Finally we assess the ability of each binning scheme to accurately
estimate the eigenvalue of the activity-only contact matrix constructed
from this distribution under different strengths of assortative mixing
(i.e.~different values of \(\alpha>0\)), with \(\sigma\) fixed at
\(\sigma=0.5\) (Figure S4).

There is no analytic solution for the eigenvalue in the assortative
case, so rather than comparing against a known truth we simply check how
quickly each scheme's estimate converges onto a stable value as the
number of bins grows. As a reference we take the Gaussian quadrature
estimate at the largest bin counts (the best available approximation to
the truth), and mark the smallest number of bins from which the Gaussian
quadrature estimate stays within 1\% of it at every larger bin count.

The Gaussian quadrature estimate carries a small even/odd sawtooth as
the number of bins increases: odd bin counts place a quadrature node
exactly at the centre of the distribution while even counts do not,
which slightly shifts the mass placed in the extreme upper tail (where
the eigenvalue is most sensitive under a sharp assortativity kernel).
Whether odd or even bins give a better approximation varies with
parameter choices. To get a reliable reference despite this, we average
the Gaussian quadrature estimates at the two largest bin counts (one
odd, one even), which removes most of the sawtooth effect. We also
report the absolute percentage difference between those two evaluations,
and flag any parameter combination where it exceeds 0.5\% (indicating
the sawtooth has not fully decayed by the maximum number of bins, so the
reference is correspondingly less certain).

\begin{figure}

\centering{

\pandocbounded{\includegraphics[keepaspectratio]{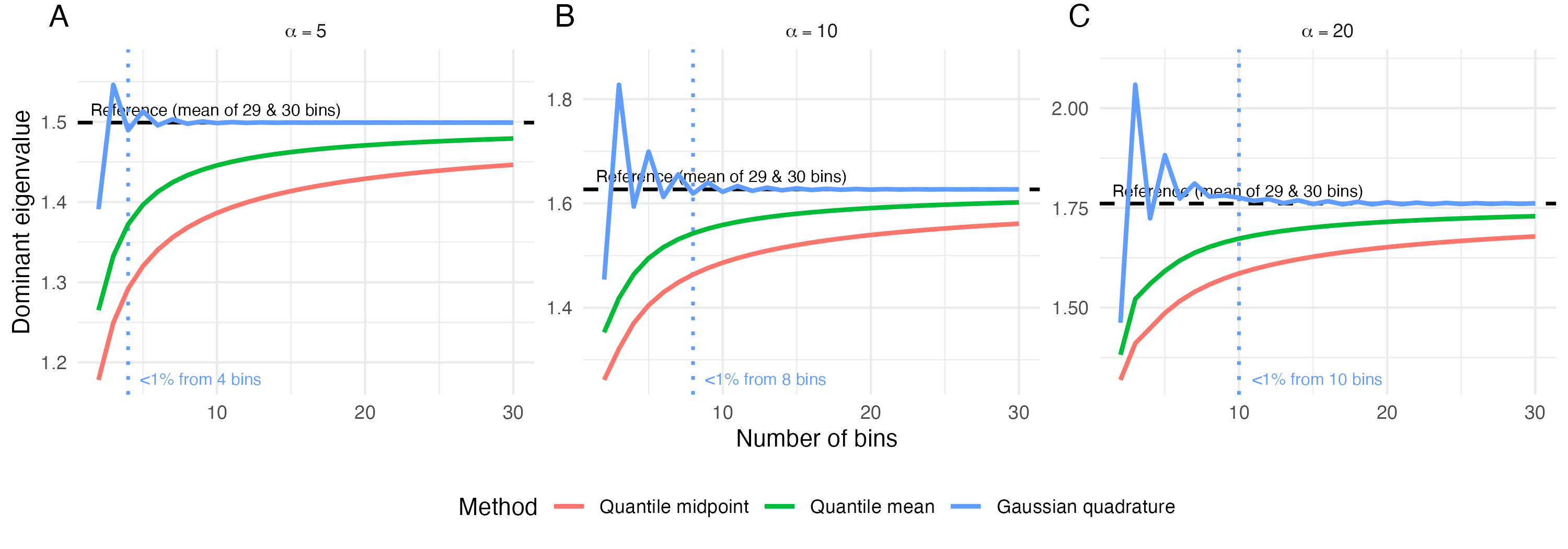}}

}

\caption{\label{fig-binning-eigenvalue-assortative}Convergence of each
binning scheme to the dominant eigenvalue of the activity-only contact
matrix under assortative mixing as the number of bins increases, at
\(\sigma=0.5\) and three values of \(\alpha\) (A: \(\alpha=5\); B:
\(\alpha=10\); C: \(\alpha=20\)). As there is no exact analytical
solution for the dominant eigenvalue in the assortative mixing case, the
horizontal dashed line shows the reference value, defined to be the mean
of the Gaussian quadrature estimates at the two largest bin counts (29
and 30), which removes most of the even/odd sawtooth effect. The
vertical dotted line marks the smallest number of bins from which the
Gaussian quadrature estimate stays within 1\% of the reference value at
every larger bin count.}

\end{figure}%

As in the proportionate case, the Gaussian quadrature scheme converges
far more quickly than either evenly-sized-bin scheme for each value of
\(\alpha\) tested. The two quantile schemes converge slowly and, at
strong assortativity (large \(\alpha\)), are still visibly biased even
with 30 bins. Convergence is fastest at weak assortativity and slows as
\(\alpha\) increases. At the highest assortativity tested
(\(\alpha = 20\)), the dominant eigenvalue calculated under the Gaussian
quadrature scheme is most sensitive to the placement of bins in the
extreme tail of the activity distribution, and this is also where the
even/odd sawtooth persists the longest. The two approximations we
averaged to calculate the reference value still differ by around 0.07\%
at 30 bins. Nonetheless, the Gaussian quadrature estimate still
converges to a relatively stable value with a modest number of bins:
even at \(\alpha = 20\), 10 bins are sufficient for the estimate to
remain within 1\% of the reference. Note the combined age-activity model
applied in the main text to the France dataset used 20 bins.

\section{Supplementary results}

\begin{figure}[h!]
    \centering
    \includegraphics[width=\linewidth]{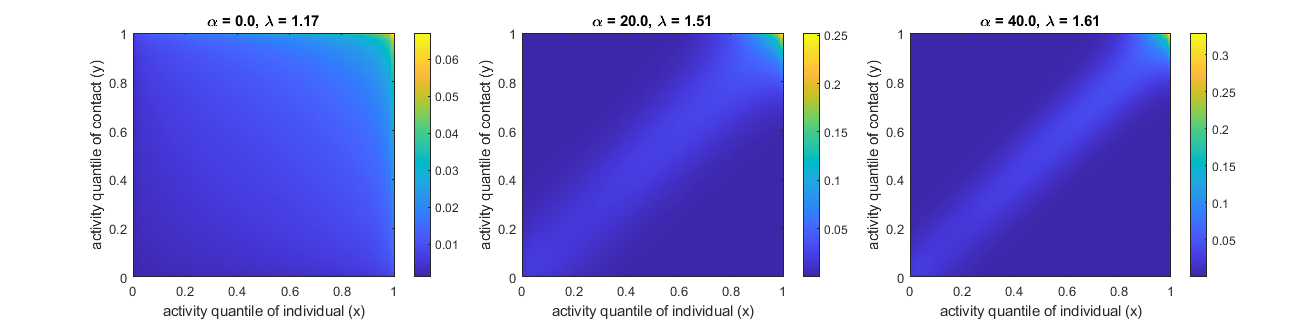}
    \caption{Examples of activity level contact matrices $C_{a,b}^{(Activity)}$ with different assortativity parameters: $\alpha=0$ corresponds to proportionate mixing; increasing $\alpha$ corresponds to more strongly assortative mixing. The value of $\lambda$ indicated above each panel shows the dominant eigenvalue of the matrix. In all cases the log activity level has a normal distribution with mean $0$ and standard deviation $\sigma=0.4$ and uses $m=100$ evenly spaced activity level bins. These examples are for illustration purposes only (the main analysis uses the Gaussian quadrature scheme to define activity level bins).  }
    \label{fig:contact_matrix_example}
\end{figure}

Supplementary Figure \ref{fig:contact_matrix_example} shows examples of the activity level contact matrices $C_{a,b}^{(Activity)}$ when the log activity level has a normal distribution with mean $0$ and standard deviation $\sigma=0.4$, constructed using $m=100$ evenly spaced activity level bins with. The Figure shows three different values of the assortativity parameter: $\alpha=0$ (i.e. proportionate mixing), $\alpha=20$ and $\alpha=40$.  These results are for visualisation purposes only (the results shown in the main text use the Gaussian quadrature method for activity level bins). 

\begin{figure}[h!]
    \centering
    \includegraphics[width=\linewidth]{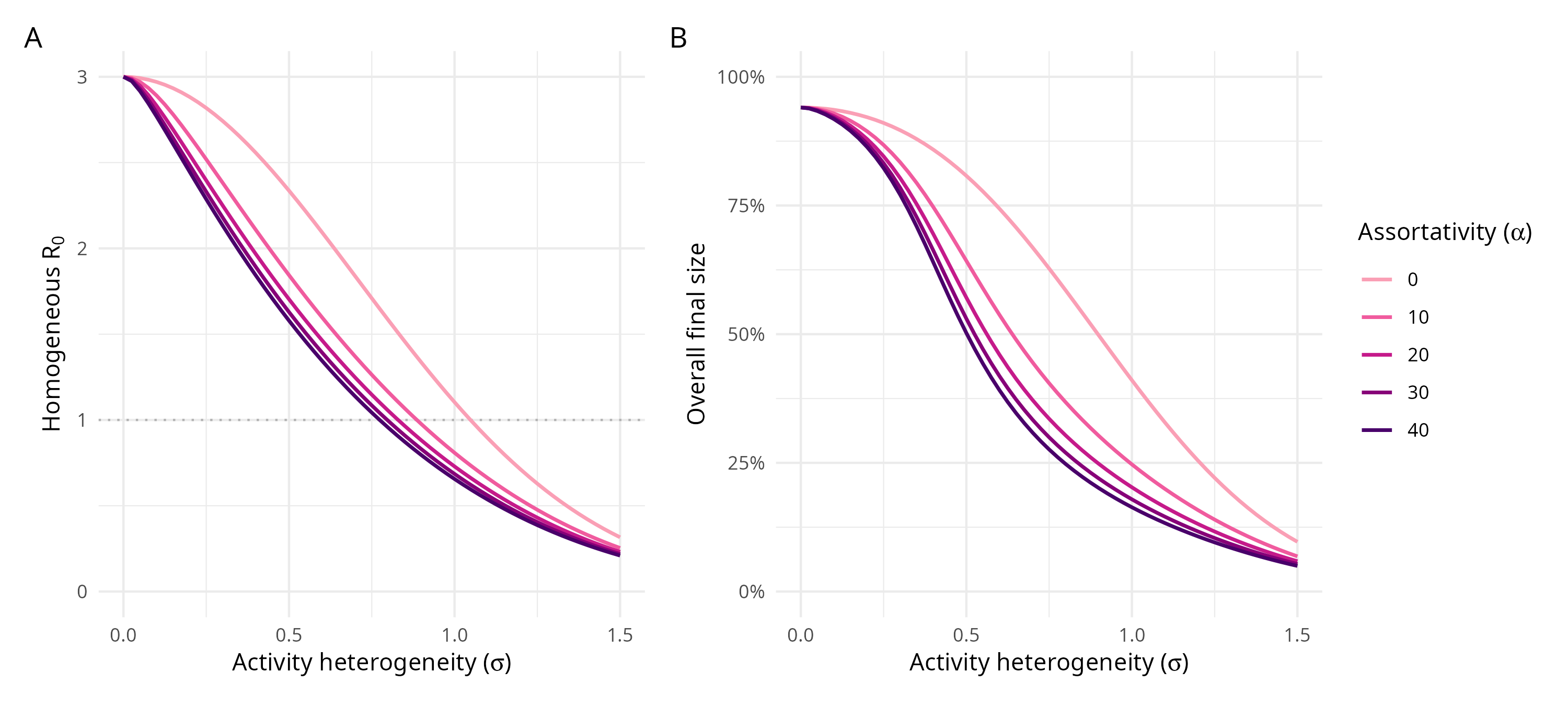}
    \caption{Effect of activity heterogeneity $\sigma$ on A) the basic reproduction number $R_0$ in the equivalent homogeneous model and B) final epidemic size, when the realised basic reproduction number in the activity-only model is held constant at $R_0=3$, with five levels of assortativity $\alpha$ (colours). At $\sigma=0$, the basic reproduction number of the homogeneous model and the activity-structured model are the same ($R_0=3$); as $\sigma$ increases, the per-contact transmission probability $\beta$ is reduced to maintain the same value of $R_0=3$ in the activity-structured model. Note this is the equivalent of Figure 2 but with the homogenoeus model's $R_0$ held fixed instead of $\beta$ held fixed.}
    \label{fig:supp_finalsize_vs_sigma}
\end{figure}

Supplementary Figure \ref{fig:supp_finalsize_vs_sigma} shows the effect of varying the activity level heterogeneity $\sigma$ when the value of the per-contact transmission probability $\beta$ is varied to hold the {\em realised} value of $R_0$ fixed. This contrasts with Figure 2 of the main article, which holds $\beta$ fixed. When the realised $R_0$ is fixed, increasing activity heterogeneity $\sigma$ or assortativity $\alpha$ always reduce the final epidemic size (Supplementary Figure \ref{fig:supp_finalsize_vs_sigma}B).

\begin{figure}[h!]
    \centering
    \includegraphics[width=\linewidth]{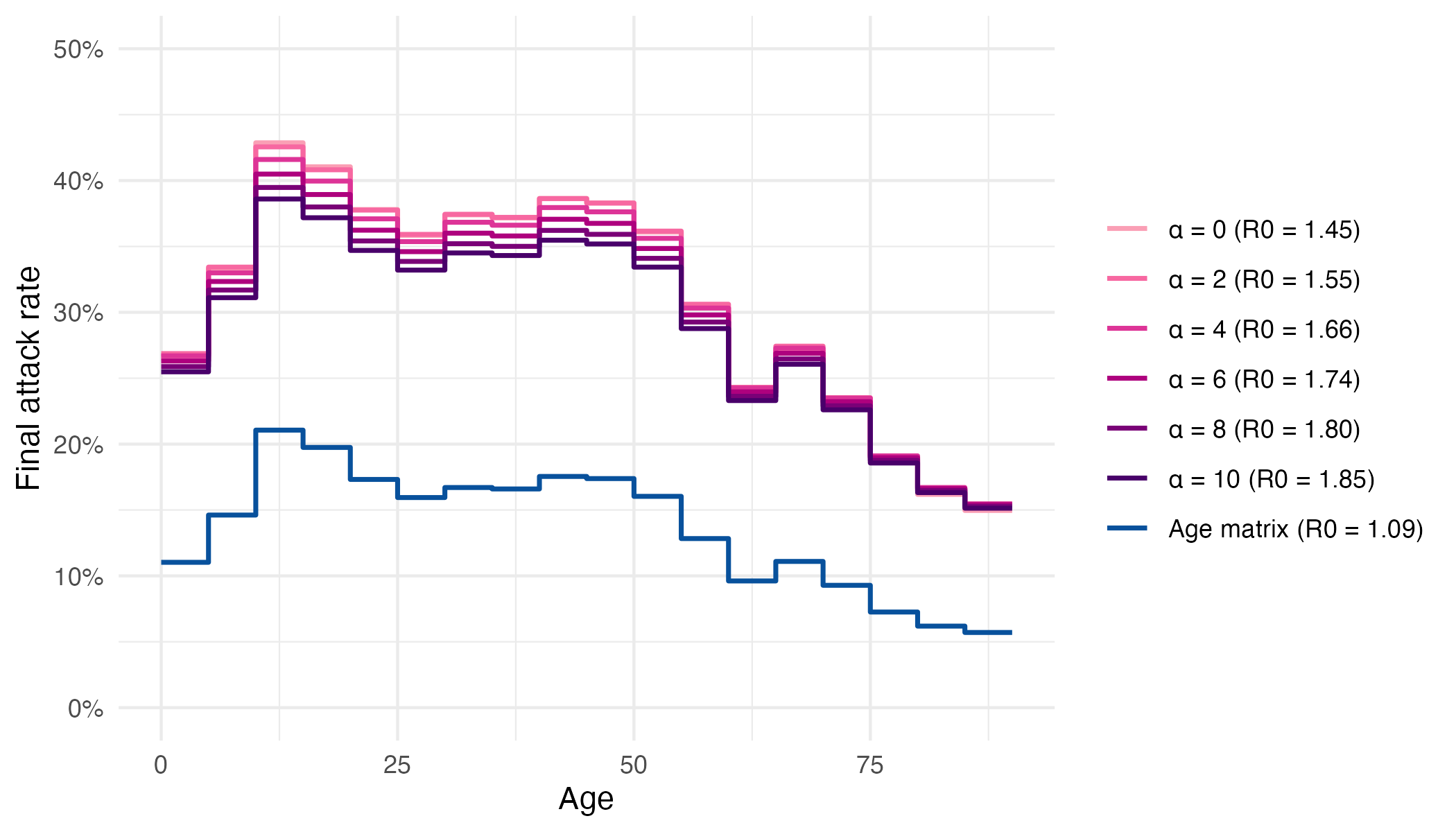}
    \caption{Final epidemic attack rates by five-year age bins using contact rates estimates from the France dataset, for the homogeneous (i.e. age-only) model (blue) and the heterogeneous model with various levels of assortativity $\alpha$ (purple shades), with fixed per-contact transmission probability of $\beta = 0.1$ and the estimated value of $\sigma$. The value of $R_0$ for each model is shown in the legend. }
    \label{fig:final_size_assortativity}
\end{figure}

Supplementary Figure \ref{fig:final_size_assortativity} shows the value of $R_0$ and the age-specific final epidemic attack rates for the France model for the homogeneous (i.e. age-only) model and for the heterogeneous model with various levels of assortativity $\alpha$. 

\end{document}